# Quantum Addition with a Late-Arriving Carry: Trading Ancilla Width for Online T-Depth

Khadijeh Ghaderi[1], Monireh Houshmand[2*], Somayyeh Jafarali Jassbi[1]

[1] Department of Computer Engineering, SR.C., Islamic Azad University, Tehran, Iran

[2*] Department of Electrical Engineering, Imam Reza International University, Mashhad, Iran
m.hooshmand@imamreza.ac.ir

## Abstract

The depth of a quantum addition circuit describes the work from input to output, but it does not distinguish gates that must wait for a carry from those that can run while the carry is being produced. We study this distinction for a full adder that preserves both operands. Our first result is an exact five-wire circuit: one clean work qubit allows all four T/T† gates to run before the carry arrives. A parity measurement and conditional Clifford correction then complete the addition without revealing the carry. Our second result is a matching width distinction. For the same binary input and output interface, no four-wire circuit can finish with Clifford gates and Pauli measurements alone; we give a four-wire circuit that needs just one online T layer. The five-wire design does not reduce the total T count: compared with a serial direct schedule, it increases the mean CNOT count from 8 to 11 and the total depth from 14 to 15 or 16 layers. We derive the readout and feedback threshold below which it finishes sooner, and prove that cascading the cells yields coherent ripple addition with one feedback stage per bit.

Keywords: quantum addition; delayed input; T-depth; measurement and feed-forward; workspace lower bound

# 1. Introduction

Addition is often one step in a longer quantum computation: its inputs are produced by earlier operations, and its outputs become inputs to later ones, as in the arithmetic networks for modular exponentiation of Vedral, Barenco and Ekert [1]. The time available for an addition therefore depends not only on how many gates the circuit contains, but also on when its inputs become available. The familiar ripple adder illustrates the distinction. At a given bit position, the two operand qubits can already be present while the preceding position is still producing the carry. Work that uses only the operands can occupy this waiting interval; work that needs the carry must wait with it.

Existing adder designs illuminate different aspects of this timing problem. Ripple and carry-lookahead circuits trade register depth against workspace [2, 3], while temporary logical ANDs reduce the cost of erasing intermediate products [4]. Resource estimates that account for both magic-state supply and classical reaction time further show why gate counts alone need not predict execution time [5, 15]. These results do not, however, determine what must remain to be done at a single full adder once its carry arrives. Even for a cell that returns both operands [6], a total T count does not tell us whether its T gates must act on the late input, or whether one more work qubit would allow all of them to run beforehand.

We ask this question for an exact, coherent addition: neither the operands nor the incoming carry may be read out as classical data. We call operations before carry arrival offline and those after it online. The distinction matters when the carry is on the critical path. Moving a T layer offline can shorten the wait for the next cell, but only if the operand preparation finishes in time and the measurement and feedback used in its place are fast enough.

Our construction uses a simple property of binary addition. If the operands agree, the outgoing carry is already fixed; if they differ, it equals the incoming carry. Thus changing a trial carry changes the outgoing carry precisely when the operands differ. With one clean work qubit, we prepare a coherent trial before the true carry arrives. A parity measurement then tells us whether to apply a correction, without revealing the carry itself. We prove that both outcomes implement the same arithmetic map, including its relative phases. All four $T/T^\dagger$ gates are in the preparation.

We also determine what is possible without that work qubit. For the fixed four-wire binary interface, arbitrary offline preparation cannot make an exact completion possible using only online Clifford gates, Pauli measurements and classical feedback. A matching four-wire construction requires just one online T layer. Finally, we prove that the cells compose coherently in an n-bit ripple adder and compare explicit schedules. The comparison identifies the price of zero online T-depth: extra workspace and a readout on the carry path, rather than a reduction in total T count.

Section 2 places the arrival-time question in the context of earlier adders. Section 3 defines the interface and gives the circuit; Sections 4 and 5 prove its correctness and the four-wire lower bound, respectively. Section 6 compares and verifies the single-cell schedules. Section 7 extends the construction to a register, and Section 8 identifies the readout and feedback latencies at which the five-wire schedule ceases to save time.

# 2. Related work

## 2.1 Arithmetic interface and carry propagation

Cuccaro et al. [2] give a linear-depth ripple adder using a single ancillary qubit. Their majority/unmajority structure reuses register space. Draper et al. [3] instead compute carries by lookahead, reaching logarithmic depth with linear ancillary space. These are register-level depth–space trade-offs [16]. Our construction neither improves their asymptotic depth nor matches their output conventions in every variant: it preserves both input registers and produces separate binary output bits. The relevant comparison is the set of gates that still require an unknown incoming carry. Draper’s Fourier-basis adder [7] takes a different route: addition is expressed through phase rotations rather than a chain of binary carries. Its native rotation depth therefore does not measure the binary carry latency considered here.

Papakonstantinou’s PPKN preprint [6] gives a closer functional comparator: on a clean carry target, its four-wire cell preserves both operands and computes the sum and carry using one Toffoli and five CNOTs. This matches our arithmetic interface up to wire order. Section 6 therefore compiles a direct cell based on the same majority factorization, permits it to preprocess the early inputs, and gives both cells the same four-T clean-target AND. The online counts there are our schedules, not figures reported in [6]. We cite the arXiv preprint, not a peer-reviewed validation. We select it for its input/output convention, not for a claim to the best circuit. Section 6 also compiles an independent generate/propagate comparator using [4].

## 2.2 Non-Clifford resources and their timing

Gottesman and Chuang [8] show how prepared states, measurements and conditional operations can implement gates through teleportation. Thus shifting quantum work into preparation is not itself a new computational principle. Here the prepared state depends on the unknown quantum operands already present, and the correction depends on their parity; the resource is not a free, generic gate state. The distinction between Clifford processing and a separately prepared non-Clifford resource also underlies magic-state distillation [9]. Our logical model counts T gates; it does not assign a factory cost to them.

Gidney’s temporary logical AND [4] uses four T gates to compute a clean-target product and admits measurement-assisted uncomputation. Our carry target is retained, not uncomputed, so we charge the forward product in full. Gidney’s block-lookahead study [5] also distinguishes waiting for magic states from waiting for classical reactions. This distinction limits our conclusion: a Clifford-only online stage can still lose to a direct circuit if feedback is expensive.

These references motivate different comparators rather than a single league table. We use [6] to hold the arithmetic task fixed, [4] to hold the product primitive fixed, and [2, 3, 5] to interpret register-level costs. Our claim is an upper and lower bound under an explicit arrival model, not a historical priority claim for measurement-based arithmetic.

Takahashi, Tani and Kunihiro [10] minimize workspace in a different interface: their linear-depth register adder uses no ancillary qubits and has size $7n - 6$ in its native gate library. Trisetyarso and Van Meter [11] realize carry lookahead on a cluster state. Their logarithmic measurement depth exploits a graph prepared for a register-wide computation; its qubits and entangling operations are resources, not free online ancillas. Table 2 compares the native metrics without converting a Toffoli, a cluster measurement or a feedback round into a T layer.

# 3. Model and proposed circuit

**Definition (late-arriving carry).** The incoming carry c is late-arriving if the operands a and b and the clean carry target d are accessible before c, and every operation before its arrival acts as the identity on c. For one cell, arrival defines a single handoff: operations before it are offline, and operations from that point onward are online. This is a constraint on access, not on the state of c: the carry may already be entangled with an external reference.

Bits in Boolean expressions take values in {0,1}; juxtaposition means AND and $\oplus$ denotes XOR. On wires (a,b,c,d), with d initially zero, the required isometry V acts on the three input bits as follows:

$$V|a,b,c\rangle = |a,b,s,m\rangle, s = a \oplus b \oplus c, m = ab \oplus (a \oplus b)\, c \quad (1)$$

Interface and correctness. The four named qubits are a and b (operands, returned on the same wires), c (unknown incoming carry, overwritten by s), and d (clean $|0\rangle$ target, returned as m). At width four, only a, b and d are accessible before arrival. Exactness means the channel $\rho \mapsto V\rho V^{+}$, also tensored with the identity on any external reference. Operand preservation refers to basis labels extended linearly: the operands can become entangled with their legitimate outputs. No discarded system may retain input-dependent information.

Cost model. The notation $T/T^{+}$ refers only to $T = \mathrm{diag}(1, \exp(i\pi/4))$ and its inverse $T^{\dagger}$, each charged once. It does not denote arbitrary non-Clifford gates or $\mathrm{diag}(1, \exp(i\pi/8))$. Our netlists use H, $S^{+}$, CX, T and $T^{\dagger}$. The online protocol class (“Clifford-only completion”) is broader than unitary Clifford circuits: it permits any qubit Clifford (a unitary normalizing the Pauli group), projective measurements of Hermitian Pauli observables, and conditional Cliffords. A Z measurement is computational-basis readout. Classical memory, communication and adaptive choice of subsequent allowed operations are unrestricted. Finite repeated measurements and Pauli-conditioned resets are allowed. All outcomes are included; there is no postselection.

**Online T-depth.** For a given schedule, this is the number of successive layers of T or $T^{\dagger}$ gates after the handoff; gates in one layer act in parallel on distinct qubits. For an adaptive schedule we take the maximum over outcomes. Zero online T-depth does not mean zero online latency: Clifford gates, readout and classical feed-forward can still lie on the critical path.

Width counts accessible logical qubits, not classical bits. For the four-wire impossibility result an arbitrary offline quantum instrument may act on a,b,d with unlimited finite depth, non-Clifford states, entangling operations and temporary ancillas independent of the input. Its only handoff is a,b,d and classical data: no quantum interaction with, measurement of, or later message from a retained environment is allowed after handoff. The map acts as the identity on c and any reference. The construction uses the same model with one additional clean qubit e crossing the handoff. We assume unrestricted logical connectivity; neither higher-dimensional carriers nor uncounted borrowed (dirty) qubits are available.

**Notation used in the cell and its proof**

| Symbol | Meaning |
| --- | --- |
| **a, b; c** | Operand wires (preserved); incoming carry wire (overwritten by the sum). |
| **d, e** | Clean carry target and optional clean work qubit; each starts in $\lvert 0\rangle$, uncorrelated with the input. |
| **s, m** | Output sum and carry bits defined in Eq. (1). |
| **r; k** | Coherent trial-carry label; classical parity outcome $k = r \oplus c$ on basis labels. |
| **V, R, $K_k$** | Ideal addition isometry, offline preparation isometry and unnormalized corrected map for outcome k, respectively. |

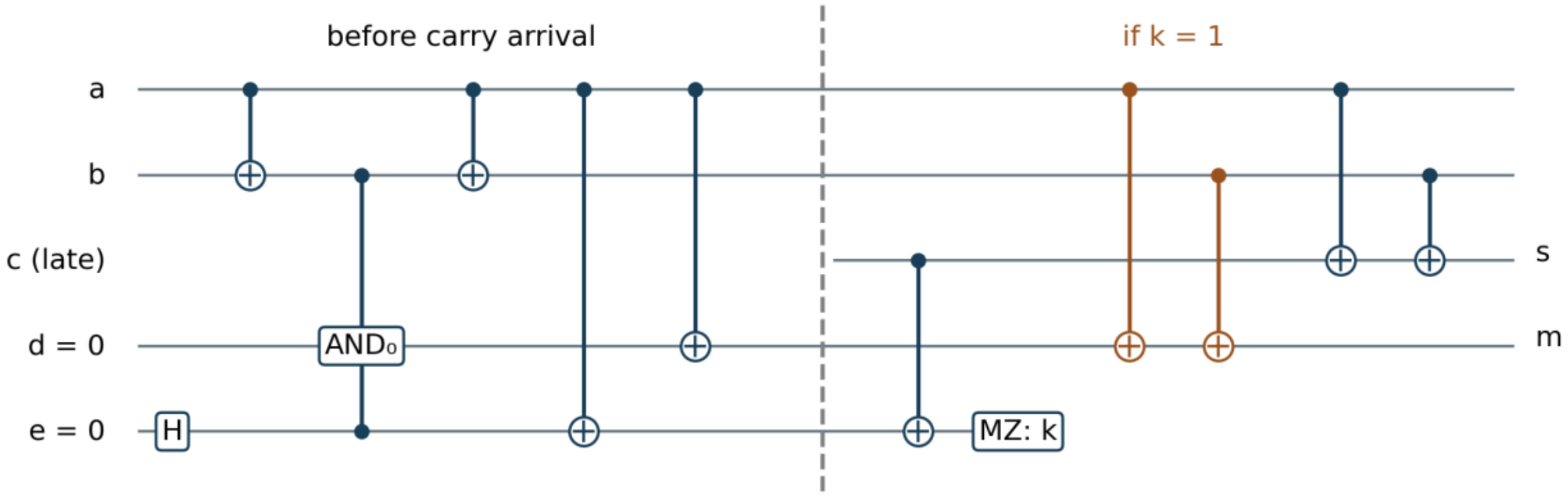

**Figure 1. The dashed line marks the arrival of c. Measuring e yields k. The two gates marked “if k = 1”, CX(a,d) and CX(b,d), correct the carry; skip both if k = 0. The final two gates write the sum on c in either branch.**

### 3.1 Prepare the trial carry

Before the incoming carry c is available, the operands a and b, the carry target d and a clean work qubit e are already accessible. The label r below denotes a coherent trial carry, not a measurement outcome. Apply H(e), CX(a,b), $AND_o$ (b,e,d), CX(a,b), CX(a,e), CX(a,d), in that order. If u labels the bit created by H, the final trial bit is $r = u \oplus a$ and $d = a \oplus (a \oplus b)u$. Substitution gives $d = m(a,b,r)$, and b has been restored. Relabeling the two equal amplitudes leaves the early registers in

$$R| a , b \rangle = \left(\frac{1}{\sqrt{2}}\right) \sum_r |a, b, m(a, b, r), r\rangle \quad on\ (a, b, d, e) \quad (2)$$

## 4. Exactness of the construction

### 4.1 Clean-target product, including its phase

Write $T = \mathrm{diag}(1, \exp(i\pi/4))$, $S = T^2$. The exact $AND_0$ used throughout has controls x,y and target t initially in $|0\rangle$. Execute the following sequence from left to right:

$H_t$ ; $T_t$ ; CX(y,t) ; $T^\dagger{}_t$ ; CX(x,t) ; $T_t$ ; CX(y,t) ; $T^\dagger{}_t$ ; $H_t$ ; $S^\dagger{}_t$.

Let q label the bit after the first H. Before the final H the bit is $q \oplus x$, with phase $\exp(i\pi P/4)$, where the signed sum in P is evaluated over the integers:

$$P = q - (q \oplus y) + (q \oplus x \oplus y) - (q \oplus x)$$

If x or y is zero, P vanishes and the pre-H state is $|+\rangle$. If $x = y = 1$, P takes values −2 and +2 for q = 0 and 1. Accounting for the final bit $q \oplus 1$ gives $i|-\rangle$. The last H and $S^+$ therefore produce $|0\rangle$ and $|1\rangle$, respectively, with coefficient +1. The four T/$T^\dagger$ gates implement an exact product on the clean-target subspace, not an unrestricted four-T Toffoli.

Primitive attribution. $AND_0$ is a clean-target four-T product of the kind used in temporary logical ANDs [4]; we claim no new AND synthesis or four-T unrestricted Toffoli. We specify a particular phase convention so the reader can reproduce the branch maps. The integer signs in P track the exponents of T versus $T^\dagger$; reducing the parities modulo two before adding those exponents as integers is essential. $S^+$ cancels the residual i only on the product-one component.

### 4.2 Join the trial to the input

Apply CX(c,e), measure e in the Z basis, and call the result k. If k = 1, apply CX(a,d) and CX(b,d). In both branches apply CX(a,c) and CX(b,c) to obtain s. This circuit measures the parity observable $Z_c \otimes Z_e$ indirectly: CX(c,e) writes the parity onto e, and only e is read out. The carry wire is never measured. As Theorem 1 shows, the outcome distribution is independent of the input. Thus k selects a correction, not a successful run; both outcomes are retained.

Theorem 1 (exact branch operators). For $k \in \{0,1\}$, let $K_k$ be the unnormalized map obtained by projecting onto outcome k, removing the measured wire, and applying its prescribed correction. Then $K_k = V/\sqrt{2}$.

Proof.

For a basis input the projection selects $r = c \oplus k$ in (2), with real coefficient $1/\sqrt{2}$. By (1), $m(a,b,c \oplus k) = m(a,b,c) \oplus k(a \oplus b)$. The two conditional CNOTs cancel the last term. The unconditional pair writes s without disturbing d. This gives the stated operator identity on every basis ket, hence on the entire input space. Summing the two branch channels yields $V\rho V^\dagger$, unchanged if the input is entangled with a reference on which the circuit acts trivially. Each outcome has probability 1/2 independently of the input. No postselection or relative-phase convention is needed. ■

Normalization and reuse. With the computational-basis measurement bras $\langle k|$ and the gate phases above, the scalar in each Kraus operator is real and positive; a different common phase convention for a branch has no observable effect. Since $K_k^\dagger K_k = I/2$, dividing the unnormalized output $K_k \rho K_k^\dagger$ by its probability gives $V\rho V^\dagger$ for either outcome. The joint state of the four outputs and the measured wire is $V\rho V^\dagger \otimes (|0\rangle\langle 0| + |1\rangle\langle 1|)/2$ after forgetting the record. If the record is kept, e is $|k\rangle$ and may be reset by $X^k$ for reuse. This optional conditional X is not needed for the adder output and is counted separately.

## 5. A matching lower bound on workspace

Theorem 2 (handoff-width separation). For the fixed binary interface (1), no deterministic exact protocol with only a,b,c,d accessible online can finish by stabilizer operations as defined in Section 3. This remains true with arbitrary discarded offline workspace. Figure 1 achieves the task with one additional accessible qubit initialized to $|0\rangle$. Necessity concerns accessible width; it does not assert that every possible fifth wire must start clean.

Proof. Trace out any permanently inaccessible environment at the handoff. For offline record j the resulting completely positive map has Kraus operators $A_{jl}$ from the two operand inputs (d starts clean) to a,b,d. Its action on the full input is $A_{jl} \otimes I_c$, up to wire order. The refinement index l need not be known to the controller. For online transcript h, let $B_{jh}$ be the ordered product of the selected Clifford gates and Pauli projectors. Thus $L = B_{jh}(A_{jl} \otimes I_c)$ is one Kraus operator in a decomposition of the complete channel. Exactness requires

$\Sigma\, |L\rangle\langle L| = |V\rangle\langle V|$, where double kets denote vectorization. The right-hand side has rank one. For any vector orthogonal to $|V\rangle$, its expectation on the left is a sum of squared overlaps with the vectors $|L\rangle$. That sum vanishes, so each overlap vanishes separately. Hence every nonzero L equals $\alpha V$ with $\alpha \neq 0$. In particular its image is the full eight-dimensional image of V. Consider any such branch.

### 5.1 Branches with an online measurement

The output image lies in no eigenspace of a nonidentity Pauli (ignoring scalar phases). Indeed it contains each computational ket $|a,b,s,m\rangle$ individually. Any Pauli with an X or Y component takes that ket to an orthogonal ket. A diagonal Pauli would instead require a constant affine parity of a,b,s,m. The bits a,b,s range independently. Any nontrivial such relation must thus express m as an affine function of a,b,s. At $s = 0$, $c = a \oplus b$ and m = a OR b, which is not affine. This excludes a diagonal Pauli as well.

Take the last nontrivial online Pauli measurement on a non-vanishing branch. The measurement projects the 4-qubit state onto a 1-dimensional stabilizer eigenspace of the measured observable. Any subsequent adaptive operations within this branch consist solely of unitary Clifford gates $C_h$ and classical feed-forward, which map stabilizer states to stabilizer states. Consequently, for any fixed branch $h$, the output channel Kraus operator $L$ has a rank at most that of the post-measurement subspace (i.e., at most $2^{4-1} = 8$ for pure inputs, but constrained to a stabilizer subspace). However, as established above, exactness requires $L = \alpha V$ for non-zero $\alpha$, implying that the image of $L$must span the entire 8-dimensional arithmetic manifold $\text{span}\{|, a, b, sm\rangle\}$. As proved in the affine-invariance argument, this manifold contains no non-trivial Pauli stabilizer. Because a non-trivial projective measurement strictly constrains the output to an eigenspace of some Pauli operator $C_h P C_h^{\dagger}$, this contradicts the stabilizer-free nature of the full adder image. Refining a reset into a measurement and conditional Pauli gives the same conclusion. All four fixed output wires must be returned.

## 5.2 Measurement-free online branches

On such a branch let U be the fixed online Clifford. Flipping the arriving c commutes through U as one fixed Pauli, $P = U X_c U^{\dagger}$. Offline operations cannot depend on that flip. Because the branch is proportional to V, P must take each correct output to its partner with the opposite carry input. But the output bit-flip mask on (a,b,s,m) would then be $(0,0,1,a \oplus b)$. A Pauli has a fixed bit-flip mask, whereas this mask depends on the operands. This contradiction proves necessity. Figure 1 proves sufficiency. ■

Scope. Classical advice produced offline, adaptive corrections and repeated Pauli readouts are covered, not excluded loopholes. A dirty or magic qubit accessed online counts as a fifth wire, even if returned unchanged. Postselection, approximate outputs and non-Pauli online measurements are outside the deterministic theorem, not established counterexamples. Only the exact heralded case below is analyzed. Qutrit interfaces and encoded outputs are potential ways around the bound by changing the interface; neither is investigated here or asserted to work. This is a single-cell bound, not a lower bound on all register adders.

What if the handoff rules change? The final-projector argument also rules out an input-independent, nonzero-probability heralded exact success map $pV(\cdot)V^{\dagger}$: apply the same rank-one argument to accepted transcripts alone. It does not prove a statement about approximate conditional outputs. Non-Pauli projectors need not leave a Pauli constraint; the proof does not establish feasibility or impossibility there. If an offline environment is later accessed, it cannot in general be traced out at handoff. Figure 1 itself uses such a retained qubit. A larger processor can supply this memory, but it is then a resource, not a counterexample at width four.

# 6. Comparison and verification

For the matched direct cell [6], compute $b \leftarrow a \oplus b$ and $c \leftarrow a \oplus c$. Write their product into d, toggle d by a, restore b by a, and toggle c by the restored b. Equation (1) follows from $m = a \oplus (a \oplus b)(a \oplus c)$. Compile the product as in Section 4.1 with x on c and y on b. Before c arrives one may execute CX(a,b) and the prefix $H_t,T_t,CX(b,t),T^{+}_t$ on t = d. The transformed c enters at the middle CNOT; the remaining two T gates on d execute in separate layers. Jones [12] gives measurement-assisted fault-tolerant Toffoli constructions. Here we instead fix the clean-target product of [4] in both cells, so that a difference in the synthesis of the product cannot account for a difference in online depth.

**Table 1. Expanded netlists per cell. Parentheses distinguish the k = 0 and k = 1 branches. A unitary Clifford count includes CX, H and S† but not measurements.**

| Metric | Direct: early / online | Trial: early / online |
| --- | --- | --- |
| **Peak qubits (whole cell)** | 4 | 5 |
| **T ; $T^{\dagger}$ counts** | 1 ; 1 / 1 ; 1 | 2 ; 2 / 0 ; 0 |
| **T-depth** | 2 / 2 | 4 / 0 |
| **CX** | 2 / 6 | 7 / (3, 5) |
| **H ; $S^{\dagger}$ counts** | 1 ; 0 / 1 ; 1 | 3 ; 1 / 0 ; 0 |
| **Unitary Cliffords** | 3 / 8 | 11 / (3, 5) |
| **Z readouts; feedback rounds** | 0 ; 0 / 0 ; 0 | 0 ; 0 / 1 ; 1 |
| **Logical depth** | 4 / 10 | 11 / (4, 5) |
| **Total logical depth** | 14 | 15 or 16 |

Depth convention. Each elementary gate or readout takes one layer. Within each segment, place each listed gate in the earliest layer consistent with wire order; disjoint gates may coincide, shared controls may not. At arrival and at readout completion we impose barriers; classical delay is not assigned a layer. On branch 1 the post-readout layers are CX(a,d); then CX(b,d) in parallel with CX(a,c); then CX(b,c). These are depths of specified schedules, not minima. Optional reset adds one X on branch 1 (mean ½), which can overlap a correction. No state factory, routing or error correction is charged.

## 6.1 State-vector check

The supplied Python program expands every $AND_0$ and propagates all eight basis columns. For each projected branch it compares every complex amplitude, including undesired entries, to the column of $V/\sqrt{2}$ computed from integer addition; for the direct circuit it compares to V. The maximum absolute entrywise discrepancy is $1.18 \times 10^{-16}$ in each trial branch and $1.57 \times 10^{-16}$ in the direct circuit. These floating-point results check the transcription; Theorem 1 supplies the exact proof.

Table 1 compares schedules, not globally minimal circuits. In particular, its two-layer direct circuit is not online-T-depth optimal. The parallel variant below attains the four-wire optimum without measurement. The three early H gates of the trial circuit are H(e) and the opening and closing H(d) in $AND_0$.

## 6.2 The four-wire intermediate point: one online T layer

Our rescheduling uses the observation that T phases on independent parity functions can be applied in parallel [13, 14]. Unlike a whole-circuit T-depth optimization, it leaves the prefix before carry arrival unchanged. In the direct online netlist, just after CX(c,d), write z for the current target bit and y for the bit on b. The consecutive operations T(d), CX(b,d), $T^+$(d) give phase $\exp[i\pi(z - (y \oplus z))/4]$ and leave $(b,d) = (y, y \oplus z)$. Both phase arguments can instead be exposed on distinct wires. Replace just these three operations by the following ordered layers:

$$CX(d,b) \;\rightarrow\; [T(d) \parallel T^+(b)] \;\rightarrow\; CX(d,b) \;\rightarrow\; CX(b,d).$$

The first gate puts $y \oplus z$ on b, the parallel gates supply exactly the same phase, and the final two gates restore b and update d. This is an operator identity on arbitrary states. All other gates and the offline prefix are unchanged. The variant adds two CNOTs but no wire or T gate. Together with Theorem 2 it settles the four-wire minimum at one online T layer within the stated Clifford+T model. It does not settle the minimum online T count (a layer can contain more than one $T/T^+$ gate).

## 6.3 An independent generate/propagate comparator

Use the alternative identity $m = ab \oplus pc$, $p = a \oplus b$. Compute ab into d with $AND_0$, put p on b with CX(a,b), and compute pc into a second clean target g using $AND_0(c,b,g)$. Its prefix H(g), T(g), CX(b,g), $T^+$(g) can run early. Once c arrives, finish this product and copy g into d by CX(g,d). Erase g by H(g) and a Z measurement: outcome j contributes $(-1)^{jpc}/\sqrt{2}$, canceled by CZ(b,c) when $j = 1$. Restore b by CX(a,b) and form s by CX(a,c), CX(b,c). This adapts the measurement-based erasure of [4]; it is not a netlist or an arrival-time result attributed to Gidney. Erasure is legal here because g is temporary, unlike the required output d. It saves the inverse AND, not the forward cost of pc.

**Table 1b. Same coherent interface, all outputs retained. Depths and counts are for the specified schedules; no cross-family optimality is assumed. The direct cells use the arithmetic factorization of [6]; the generate/propagate cell uses the temporary-product erasure of [4]. The schedules and counts are derived here.**

| Schedule | Wires | T/T† early : late | Online T layers | Total CX | Online readout | Conditional CZ |
| --- | --- | --- | --- | --- | --- | --- |
| **Direct serial [6]-based** | 4 | 2 : 2 | 2 | 8 | 0 | 0 |
| **Direct parallel** | 4 | 2 : 2 | 1 | 10 | 0 | 0 |
| **Generate/propagate [4]-based** | 5 | 6 : 2 | 2 | 11 | 1 | 0 or 1[1] |
| **Trial carry** | 5 | 4 : 0 | 0 | 10 or 12 | 1 | 0 |

[1] CZ is counted separately from CX and applied only if $j = 1$. The five-wire generate/propagate schedule uses 5 early and 6 online CX gates. It is an independent comparison point, not an instance of Theorem 2: that theorem rules out zero online T-depth at width four, even with measurement-based erasure.

Table 2. Register-level comparisons in native units. The cell-level comparisons in Tables 1 and 1b fix both the output interface and the arrival schedule. Online depth is measured after $c_0$ arrives, with early work complete. A dash means that the cited work does not specify late-carry T-depth, not that the depth is zero. The $2n$ entry is for the serial cascade of Table 1, not a lower bound.

| Design | Reported or derived resource | What differs | Online T-depth |
|---|---|---|---|
| **Cuccaro et al. [2]** | 1 ancilla; $2n + O(1)$ Toffolis; linear depth | In-place ripple | — |
| **Draper et al. [3]** | $O(\log n)$ depth, $O(n)$ ancillas | Carry lookahead | — |
| **Gidney [4]** | $4n + O(1)$ T gates | Temporary products; in-place sum | — |
| **Takahashi et al. [10]** | $7n - 6$ native gates; 0 ancillas | In-place register addition | — |
| **Cluster QCLA [11], App. C** | Out-of-place depth: $\lfloor \log_2 n \rfloor + \lfloor \log_2(n/3) \rfloor + 7$ ($n \geq 3$) | Cluster-state measurement layers | — |
| **Matched direct ripple** | $4n$ T gates, $8n$ CX, $3n + 1$ wires | Same outputs; direct cells of Table 1 | $2n$ |
| **Trial-carry ripple** | $4n$ T gates, mean $11n$ CX, $4n + 1$ wires | All T gates early; $n$ joins | 0 |

The direct register counts follow by cascading $n$ direct cells with one clean carry target each. In particular, the extra $n$ wires in the parallel trial preparation are not hidden by comparing it to an in-place adder. Neither table establishes a global best T count. For $n = 2$, the direct circuit has four operands, $c_0$ and $d_0,d_1$ (seven wires); the trial circuit also has $e_0,e_1$ (nine). The intermediate carry on $d_0$ is overwritten by $s_1$; it is already counted.

## 7. Extension to n-bit binary addition

Theorem 3 (operand-preserving ripple). Let $A$ and $B$ be unsigned $n$-bit operands ($n \geq 1$), and $c_0$ an incoming qubit. If all operand wires are accessible before $c_0$ arrives, $n$ trial-carry cells realize the coherent isometry that preserves $A,B$ and returns the $n + 1$ binary digits of $A + B + c_0$. This schedule uses at most $4n + 1$ logical wires, $4n$ early $T/T^{\dagger}$ gates and no online $T/T^{+}$ gates.

Construction. Allocate two clean wires $d_i,e_i$ at each bit position $i$, numbered from zero. Apply the early preparations $R_i$ in parallel; their wire sets are disjoint. Join the cell at position zero to $c_0$. At each following position, use the preceding $d$ wire, now carrying $c_i$, as the incoming wire. The join overwrites that incoming wire with $s_i$ and returns $d_i$ as $c_{i+1}$. The last $d$ wire retains $c_n$. Thus no carry is copied and no intermediate carry register needs to be erased.

Proof. At position $i$, Theorem 1 applies even when $c_i$ is entangled with the already emitted sum or with higher operands. Early preparations on later cells commute with earlier joins because they act on disjoint wires. Equivalently, fix any measurement string $(k_0,\ldots,k_{n-1})$; replacing each corrected cell by its branch isometry contributes a factor $1/\sqrt{2}$ independent of the basis input. The full branch is therefore the ideal ripple isometry times $2^{-n/2}$. On each basis column the recurrence is

$$a_i + b_i + c_i = s_i + 2c_{i+1}.$$

Multiply by $2^i$ and sum from $i = 0$ to $n - 1$. Every interior carry cancels between the two sides, giving

$$A + B + c_0 = \Sigma_i 2^i s_i + 2^n c_n.$$

The operand wires are restored cell by cell. The basis identity specifies ordinary binary digits; the branch identity preserves all relative amplitudes. Summing over the $2^n$ possible measurement strings gives exactly the required channel. The live allocation is 2n operands, 2n target/trial wires and one incoming carry. Each product contributes four early T gates; disjoint products can run in four parallel T layers given adequate supply. ■

For a record of Hamming weight w, online CNOT count is $3n + 2w$; including preparation it is $10n + 2w$. Every string has probability $2^{-n}$, so the means are 4n online and 11n total, and the worst cases are $5n$ and $12n$. The schedule uses n measurement/feedback stages. The $4n + 1$ wires are an upper bound, not a register-level optimum. With all trials prepared before $c_0$ arrives, their e wires must remain live until their respective joins in this construction. One may reset and recycle a single e serially ($3n + 2$ wires), but then later cells perform T gates after $c_0$ arrives. That variant no longer has zero online T-depth relative to the global handoff.

## 8. Discussion and conclusion

A delayed quantum input changes which arithmetic optimizations are useful. Here the Boolean difference of the two possible carries is linear, so a parity measurement can select a trial branch and a pair of conditional CNOTs can repair it. The image of the exact arithmetic isometry, on the other hand, admits no nontrivial Pauli stabilizer. These two facts give a constructive upper bound and a matching impossibility result for the number of live logical wires.

Latency is distinct from count. Suppose preparation is complete when c arrives. Let C be the duration of a Clifford gate layer, T the duration of one T/T† layer (including any injection cost), and L the duration of Z readout plus classical decoding and delivery of its result. All are times, not gate counts. Reserve L on both branches. Gates on disjoint wires in the specified layer run concurrently; costs of waiting for factories, wiring and idle errors are otherwise omitted. These are schedule comparisons, not architecture-independent speed predictions [15].

### 8.1 Break-even latency

The serial direct online schedule costs $8C + 2T$; the parallel direct schedule costs $10C + T$. In the trial circuit one CX precedes readout and two or three Clifford layers follow it: latency is $3C + L$ or $4C + L$. To beat both direct schedules in expectation, L must be below $\min(4.5C + 2T, 6.5C + T)$. To win even on the slower branch, replace 4.5 and 6.5 by 4 and 6. Equality is a tie. Table 1 waits for readout before forming the sum. After CX(c,e), the unconditional sum gate $CX(a,c)$ could instead run during readout of e if the hardware permits. Such overlap could change the thresholds; the carry repair CX(a,d) still depends on k.

**Table 3. Maximum readout-plus-feedback time in units of T for a trial win against the faster of the two four-wire schedules (strict inequality). Illustrative ratios, not device measurements.**

| T/C | Binding direct schedule | Mean: L/T below | Worst: L/T below |
|---|---|---|---|
| **1** | Serial | 6.50 | 6.00 |
| **4** | Parallel | 2.625 | 2.50 |
| **10** | Parallel | 1.65 | 1.60 |

**Worked example.** Let $T = 10C$. The parallel direct schedule takes $10C + T = 20C$. Using the mean trial latency $3.5C + L$, we obtain $23.5C$ when $L = 2T$, so the direct schedule is faster; when $L = T$, the trial schedule takes $13.5C$, so the trial schedule is faster.

If early work cannot be hidden, add max(0, preparation time − available lead time) to each corresponding online latency before comparing. The extra live qubit is a separate feasibility constraint.

## 8.2 Clean preparation versus a borrowed qubit

A dirty borrowed wire must be returned with its unknown state and all reference correlations intact. Figure 1 is not such a construction. For e initially $|1\rangle$, its opening H gives the trial label u a sign $(-1)^u$. Since $u = a \oplus c \oplus k$ on branch k, a coherent input acquires the nonconstant sign $(-1)^{a+c}$ up to branch phase. Measuring e also fails to return an arbitrary borrowed state. An expendable uninitialized wire can instead be reset before preparation, but this is not borrowing. For this unmodified initialization the post-H amplitudes must be equal with the same phase, i.e. the input must be $|0\rangle$ up to phase; purity alone is insufficient. No general dirty-wire sufficiency or impossibility follows from the width theorem.